\documentclass[letterpaper,10pt,pra,twocolumn,nofootinbib]{revtex4-2}
\pdfoutput=1

\usepackage{graphicx}
\usepackage{xcolor}
\usepackage{hyperref}
\usepackage{amsmath,amsfonts,amssymb,braket}

\newcommand{\CC}{{\mathbb{C}}}
\newcommand{\ZZ}{{\mathbb{Z}}}
\newcommand{\HH}{{\mathbb{H}}}

\newcommand{\calA}{{\mathcal{A}}}
\newcommand{\calC}{{\mathcal{C}}}
\newcommand{\calD}{{\mathcal{D}}}

\newcommand{\one}{{\mathbf{1}}}
\newcommand{\ii}{{\mathrm{i}}}
\newcommand{\dd}{{\mathsf{d}}} 

\DeclareMathOperator*{\Mat}{{\mathsf{Mat}}}

\begin{document}
\title{Gapped boundaries of abelian anyon theories with no Lagrangian subgroup}
\author{Jeongwan Haah}
\affiliation{Leinweber Institute of Theoretical Physics, Stanford University, California, USA}
\affiliation{Google Quantum AI}

\begin{abstract}
    We observe that, over an algebra of local operators on a two-dimensional lattice,
    it is possible for a Hamiltonian to realize a topological order
    without any condensable boson in the bulk
    such that the system with a spatial boundary is fully gapped.
    For example, the three-fermion theory can be put on a half-plane
    using a commuting projector Hamiltonian
    such that every element of the local operator algebra on the half-plane 
    acts as a scalar within the ground state subspace.
    This contradicts a conventional correspondence 
    between gapped boundaries and Lagrangian subgroups of the bulk abelian anyon theory.
    We point out that Levin's lattice-level argument for this correspondence 
    uses the tensor product structure of the local operator algebra,
    which is broken in our case.
\end{abstract}

\maketitle

\section{Introduction}

For a lattice model,
one starts by putting certain degrees of freedom 
on a discrete set of locations.
A classical picture of configurations of degrees of freedom
may help develop intuition for the system,
but ultimately all analysis of a model
must be based on the operator algebra.
For instance, a quantum spin is distinguished from a fermion
by commutation relations among distant operators,
not by any classical configuration picture.
Indeed, in the mathematical treatment of quantum many-body systems,
especially in an algebraic axiomatization~\cite{HaagKastler1964},
a locally generated algebra is put up front
before any Hamiltonian or a Hilbert space~\cite{BratteliRobinson1}.

We revisit the relation between a bulk topological order in~$2+1\dd$
and its boundary theory, emphasizing the role of local operator algebras.
The conventional understanding is that bulk topological order
highly constrains possible boundary theories,
exemplified by the formula~\cite{Witten1989Jones,FroehlichGabbiani1990braid,Kitaev_2005}
\begin{equation}
    \frac{1}{\sqrt{\sum_a d_a^2}} \sum_a \theta_a d_a^2 = e^{2\pi \mathrm i c_- / 8}
    \label{eq:cminustheta}
\end{equation}
relating the bulk anyons' quantum dimensions~$d_a$ and topological spins~$\theta_a$
to the chiral central charge~$c_-$ of a conformal field theory at the boundary.
Complementarily, it is understood that a gapped boundary may exist
if and only if the thermal Hall conductance vanishes
and the bulk abelian anyon theory admits a Lagrangian subgroup,
a collection of bosons with trivial mutual statistics
such that any anyon that braids trivially with
every member of the subgroup is in the
subgroup~\cite{KapustinSaulina2011,Levin2013,
FuchsSchweigertValentino2013,FreedTeleman2021,KaidiEtAl2022}.

Here, in contrast to the conventional correspondence, 
we construct a Hamiltonian~$H_\text{w/bd}$ 
in $2+1\dd$ defined on an upper half plane
such that $H_\text{w/bd}$ has an energy gap above the ground state subspace
and there is no local observable that acts nontrivially within the ground state subspace.
It is the latter property by which we claim that the Hamiltonian
has a genuinely gapped boundary.
Our construction uses an algebra that is \emph{not} a tensor product of local subalgebras~\cite{paper2},
and we will identify where the tensor structure appears in an argument~\cite{Levin2013}
for the conventional correspondence.
While there are infinitely many such examples,
obtained by combining results of~\cite{clifqca1,Haah2023invertible,nta3},
we examine the three-fermion theory in detail.

\section{The three-fermion example}

\begin{figure*}[th]
    \includegraphics[width=0.16\textwidth, trim={-10mm 0mm -10mm 0mm}, clip]{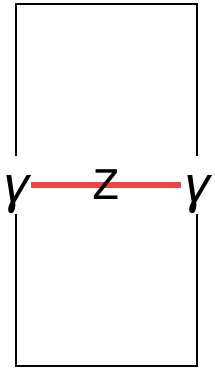}
    \qquad
    \includegraphics[width=0.16\textwidth, trim={0mm -15mm 0mm 0mm}, clip]{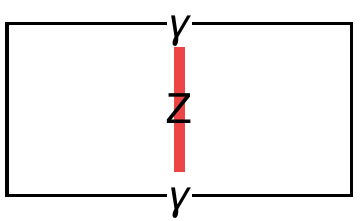}
    \qquad
    \includegraphics[width=0.16\textwidth, trim={0mm -15mm 0mm 0mm}, clip]{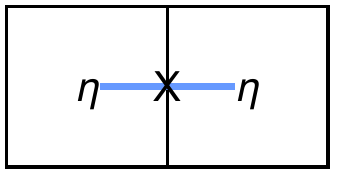}
    \qquad
    \includegraphics[width=0.16\textwidth, trim={-10mm 0mm -10mm 0mm}, clip]{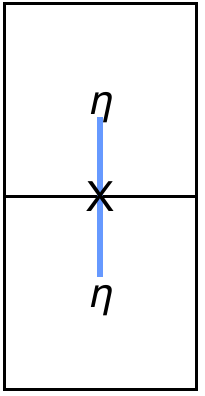}
    \\
    \includegraphics[width=0.2\textwidth, trim={23mm 10mm 15mm 5mm}, clip]{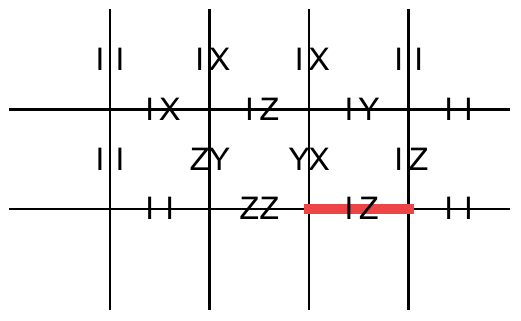}
    \qquad
    \includegraphics[width=0.15\textwidth, trim={27mm 17mm 16mm 5mm}, clip]{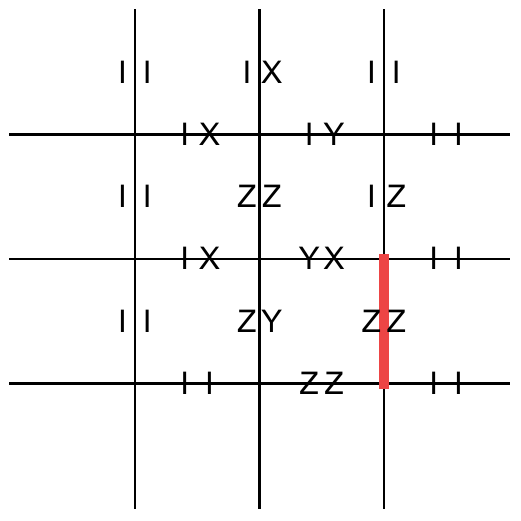}
    \qquad
    \includegraphics[width=0.2\textwidth, trim={15mm 27mm 5mm 17mm}, clip]{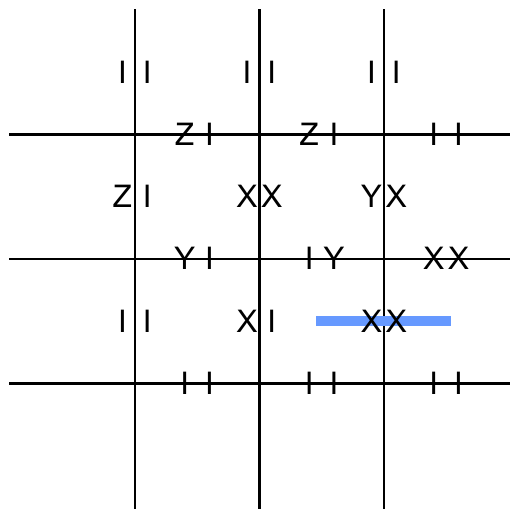}
    \qquad
    \includegraphics[width=0.15\textwidth, trim={15mm 27mm 5mm 15mm}, clip]{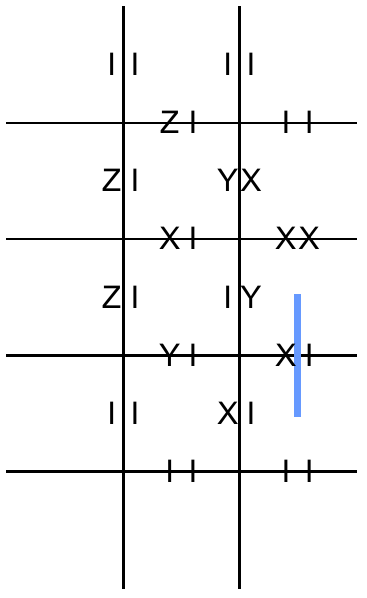}
    \caption{%
    Generators of the algebra~$\calA$.
    The top row shows the defining generators of~$\calA$
    as a subalgebra of Majoranas and qubits.
    The bottom row is a representation of~$\calA$ in the bosonic algebra 
    with two qubits per edge, which is exactly the invertible subalgebra studied in~\cite{paper2}.
    The colored edges indicate the algebra isomorphism~$\rho$~\cite{script}.
    Since $\rho(\calA) \subset \Mat(\ZZ^2,2^4)$ is invertible,
    the algebra~$\calA$ is simple with trivial center 
    and satisfies disjoint additivity and collared Haag duality.
    }
    \label{fig:gen}
\end{figure*}

\subsection{Algebra of local operators and bulk Hamiltonian}

Our algebra~$\calA$ of local operators is most easily 
recognized as a subalgebra of a familiar algebra.
Consider a square lattice with one qubit on each edge
and one Majorana mode at each vertex and each plaquette;
a unit cell contains two qubits and two Majorana modes.%
\footnote{The face-centers and vertices define a $45^\circ$
    rotated square lattice,
    whose unit cell contains one qubit and one Majorana mode.
    This leads to a slightly simpler presentation
    with a nontrivial action on the superselection sectors by the translation group, just like the Wen plaquette model~\cite{Wen2003} for the toric code.
}
We will use Pauli operators~$X$ and $Z$ on the edge qubits,
and write $\gamma$ for the Majorana operator on a vertex
and $\eta$ for that on a plaquette.
For each edge~$e$ between two vertices~$v,v' \in \partial e$, 
we define an \emph{edge} operator as
the product $\gamma_v Z_{e} \gamma_{v'}$ 
of the two Majoranas at the ends of the edge
and the Pauli~$Z$ on the edge. 
With~$\ii$, this is a hermitian operator that squares to the identity.
Similarly, for each edge~$e$ sandwiched between two plaquettes~$p,p'$,
we define a \emph{dual edge} operator 
as the product $\eta_p X_{e} \eta_{p'}$
of the Pauli~$X$ and the two Majoranas on the plaquettes.
See~\autoref{fig:gen}.
Our algebra~$\calA$ is, by definition, generated by
all the edge and the dual edge operators
(by taking $\CC$-linear combinations of finite products of the generators),
but does \emph{not} contain single-mode Majorana operators.%
\footnote{
    Though $\calA$ is not bounded-spread isomorphic to
    any tensor-product algebra~\cite{paper2},
    a fermionically stabilized version is,
    as anticipated in~\cite{nta3} and implied by~\cite{FidkowskiHastings,paper1}.
    This can be seen directly as follows.
    Adjoin
    $\gamma_v \prod_{e \in \delta v} X_e$
    and $\eta_p \prod_{e \in \partial p} Z_e$ to~$\calA$. 
    These operators satisfy the Majorana anticommutation relations
    and commute with~$\calA$.
    Since $\prod_{e \in \delta v} X_e, \prod_{e \in \partial p} Z_e \in \calA$,
    we generate all single Majorana operators
    and in turn all Pauli operators.
}
Note that the Pauli operator factor of a product of edge and dual edge operators
determines the operator up to a scalar
since 
there is a unique way to decorate Pauli~$X$, $Z$, or $XZ = -\ii Y$ 
with $\gamma$'s and $\eta$'s.

\begin{figure}
    \includegraphics[width=0.15\textwidth, trim={20mm 13mm 12mm 6mm}, clip]{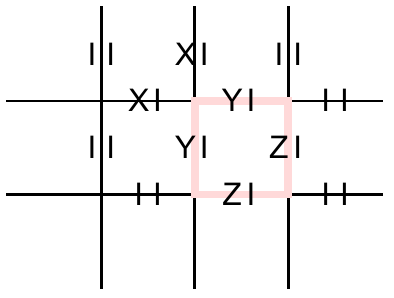}
    \qquad
    \includegraphics[width=0.15\textwidth, trim={10mm 25mm 5mm 14mm}, clip]{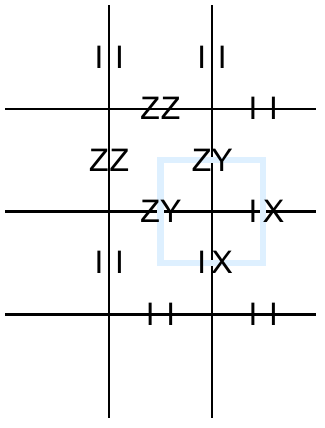}
    \caption{Bulk Hamiltonian terms~$h^Z_p$ and~$h^X_v$ from~$\calA$.
        Each term is a product of 4 generators of~$\calA$
        around a plaquette or a vertex.
        The diagram shows $\rho(h^{X,Z})$ up to signs.
    }
    \label{fig:Hbulk}
\end{figure}

We define a local Hamiltonian~$H_\text{bulk}$ as
the negative sum of $h^Z_p = Z^{\otimes 4}$ around every plaquette~$p$
and $h^X_v = X^{\otimes 4}$ around every vertex~$v$.
This is visually the same as the toric code Hamiltonian terms,
but ours should be thought of as the products of edge and dual edge operators, rather than just of Pauli operators.
Although Majorana operators do not show up in~$H_\text{bulk}$,
it is still \emph{topologically ordered} in the strong sense 
of~\cite{BravyiHastingsMichalakis2010stability}.
Namely, for any finite region~$M$ that is topologically a ball,
let $\Pi_{M^+}$ be the product of projectors onto the $(+1)$-eigenspace of
the Hamiltonian terms whose supports are within distance~$2a$ from~$M$,
where $a$ is the lattice spacing.
Then, for any observable~$O_M \in \calA$ supported on~$M$, we have
the Knill--Laflamme equation~\cite{knill2000theory}
\begin{equation}
    \Pi_{M^+} O_M \Pi_{M^+} = c(O_M) \Pi_{M^+} 
    \label{eq:tqo}
\end{equation}
where $c(O_M) \in \CC$ is a scalar.%
\footnote{%
    The proof of this equation is almost identical
    to that for the toric code:
    it suffices to show the equation where $O_M$ 
    is a product of edge and dual edge operators,
    in which case the Pauli factors of the product 
    define a $\ZZ/2$-(co)chain that must be (co)closed 
    by the commutativity with~$Z^{\otimes 4}$ and $X^{\otimes 4}$,
    which must be the (co)boundary of (dual) plaquettes
    contained in~$M$.
}
It follows that if we look for a local observable 
that could lift the potential degeneracy of the ground state,
we end up with a scalar.
This is the definite sense in which we can say $H_\text{bulk}$ is gapped.
The energy spectrum is obviously gapped because the Hamiltonian terms commute.
This alone could also happen when too few interactions are included to resolve a degeneracy,
but \eqref{eq:tqo} ensures that no such local interaction was omitted.
The ground state degeneracy on an $L \times L$ torus is~$4$, independent of~$L$,
and there are exactly 3 nontrivial topological excitations
with fusion rule~$\ZZ/2 \times \ZZ/2$ and
mutual braiding statistics~$-1$.
Because the red and blue string operators
have a dangling Majorana operator
at each end
and they anticommute when they overlap at a qubit,
all nontrivial topological excitations have topological spin~$-1$.
Hence, $H_\text{bulk}$ realizes the three-fermion theory.

\subsection{Boundary}

Continuing our emphasis on the local operator algebra,
we define our local operator algebra~$\calA_{\HH} \subset \calA$
on the upper half plane~$\HH$
to be generated by the edge and dual edge operators
that are supported on~$\HH$.

\begin{figure}
    \includegraphics[width=0.4\textwidth]{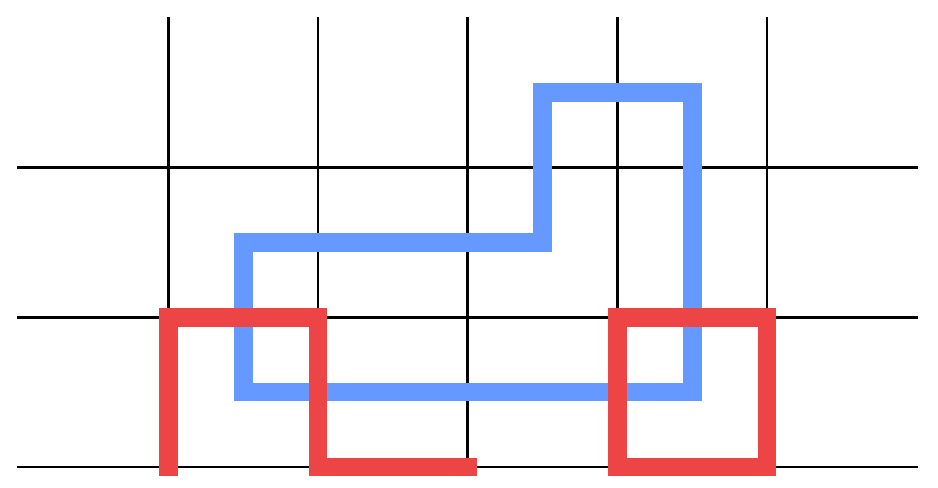}
    \caption{
        The commutant~$\calC$ includes
        closed blue dual loops and open red strings ending at~$\partial \HH$.
    }
    \label{fig:commutant}
\end{figure}

To construct a Hamiltonian on~$\HH$,
we are going to choose boundary terms that commute with all bulk terms.
To this end,
we consider the subalgebra~$\calC \subset \calA_\HH$
of operators commuting with every~$h^{X,Z}$ on~$\HH$.
With the homological interpretation of edge and dual edge operators,
we see that the commutant~$\calC$ is generated by
all closed dual loop operators (blue in~\autoref{fig:commutant})
and red string operators whose boundary points sit at the spatial boundary~$\partial \HH$.
Majorana operators appear at the homological boundary of string operators,
and hence the commutant~$\calC$ is not commutative.
However, we can choose a \emph{maximal} commutative subalgebra of~$\calC$
generated by \emph{every other} edge operator along~$\partial\HH$
in addition to~$h^{X,Z}$.
We define the boundary terms to be these edge operators:
\begin{equation}
    H_\text{w/bd} = H_{\substack{\text{bulk}\\y \ge 0}} 
    - \sum_{k=-\infty}^\infty \ii \gamma_{2k-1} Z_{(2k-1,2k)} \gamma_{2k}
\end{equation}
The energy spectrum of~$H_\text{w/bd}$ is obviously gapped above the ground state.
Note that unlike the toric code with a smooth boundary~\cite{BravyiKitaev},
our $H_\text{w/bd}$ does not include an~$X^{\otimes 3}$ term at the boundary vertex,
since it is not in~$\calA_\HH$.

Now we claim that $H_\text{w/bd}$ fulfills
the strong topological order condition~\eqref{eq:tqo}.
The gapped boundary result of this article depends on this property.
The Hamiltonian~$H_\text{w/bd}$ and the local operator algebra~$\calA_\HH$ 
\emph{with} boundary define a closed physical system,
so \eqref{eq:tqo} has the same meaning as in the bulk.

To show~\eqref{eq:tqo} with the boundary, 
we continue to use the homological interpretation of the edge and dual edge operators.
Again, it suffices to show~\eqref{eq:tqo} for a product~$O_M$ of
edge and dual edge operators,
but we restrict $M$ to be a rectangle.
If $O_M$ anticommutes with any of the terms of~$H_\text{w/bd}$,
then~$\Pi_{M^+}O_M\Pi_{M^+} = 0$,
and there is nothing further to show.
If $O_M$ commutes with every term of~$H_\text{w/bd}$,
then $O_M$ can only represent a coclosed dual blue chain
and a red chain~$r$ with homological boundary at~$\partial \HH$.
This much comes from the commutativity with the bulk Hamiltonian terms.
Further, by multiplying by some loop operator if necessary,
which is a product of red bulk Hamiltonian terms,
we may assume that $r$ is contained in~$\partial \HH$.
Then, the commutativity with boundary terms 
forces an outermost segment of~$r$ to be a boundary term,
and canceling that segment,
we inductively conclude that $O_M$ is
a product of bulk and boundary Hamiltonian terms up to scalars.
This completes the proof of~\eqref{eq:tqo}
and hence of the gapped boundary claim.

The gapped boundary is \emph{not} associated with any anyon condensation.
If there were a topologically nontrivial excitation
that can be inserted from~$\partial \HH$,
then some finite string operator starting from a point on~$\partial \HH$
must terminate at a point~$w=(x,y)$ in the bulk ($y \gg 0$),
flipping some bulk Hamiltonian term near~$w$.
Since this finite string operator must commute with all terms of~$H_\text{w/bd}$
except those near~$w$,
we can apply the homological interpretation of string operators away from~$w$.
As we have seen, 
no dual blue string operator can end near~$\partial \HH$,
and neither can any red string operator.
This is a contradiction, 
and therefore no nontrivial topological excitations
can be inserted from the spatial boundary.
We note, however, that some finitely supported string operators
in~$\calA \setminus \calA_\HH$ can introduce any of the three topologically nontrivial excitations.
Mathematically, these string operators give outer automorphisms of~$\calA_\HH$.

We can further consider a finite system on a large rectangular region~$R$.
The local operator algebra~$\calA_R$ on~$R$ can be chosen
to be generated by the edge and dual edge operators supported on~$R$.
We keep the bulk Hamiltonian terms as before, 
and can gap out all four sides with the topological order condition~\eqref{eq:tqo} fulfilled,
but the ground state degeneracy depends on the details of the boundary terms.
If the circumference of~$R$ is even
(which is automatic for a rectangular region~$R$ on a square lattice,
but one can consider more general cellulations of the plane),
then we can choose every other edge operator as a boundary Hamiltonian term,
in which case the ground state is nondegenerate
(in the irrep of~$\calA_R$ where all Hamiltonian terms are minimized).
If we insert a boundary defect,
a pair of consecutive edges on~$\partial R$ without boundary Hamiltonian terms,
then a red string can end there, and the ground state can be degenerate;
however,
the exact degeneracy requires consideration of the nontrivial center of~$\calA_R$.

\section{Contradiction?}

The existence of a gapped boundary of the three-fermion theory
contradicts the conventional understanding of the relation between a chiral edge theory 
and a bulk anyon theory.
The formula~\eqref{eq:cminustheta}
evaluates to~$-1$ on the left-hand side,
but there is apparently no gapless edge theory,
let alone any conformal field theory
that could give a chiral central charge~$c_- = 4 \bmod 8$.
The conventional correspondence between gapped boundaries and Lagrangian
subgroups~\cite{KapustinSaulina2011,KitaevKong2012,Levin2013,Kong2014}
is also broken since the three-fermion theory has no boson other than the vacuum,
whose mutual statistics complement is the full set of anyons.
One might object that our ambient system contains physical fermions,
but $\calA$ (and hence $\calA_\HH$) contains only fermion-parity-even operators.
In fact, $\calA$ can be embedded in a pure qubit algebra
(see~\autoref{fig:gen}),
and our entire construction towards~$H_\text{w/bd}$ 
can be carried out in the qubit algebra without any fermionic degrees of freedom.%
\footnote{The ambient algebra in which~$\rho(\calA)$ is embedded
should not be considered a source of huge degeneracy.
The commutant of~$\rho(\calA)$ is in fact a complementary tensor factor~\cite{Haah2023invertible,paper2}
and hence is better considered as a separate system.}

Furthermore,
a gapped boundary without any Lagrangian subgroup exists
not only for the three-fermion theory
but also for any abelian anyon theory 
where the fusion rule is a cyclic group~$\ZZ/p$ for odd prime~$p$,
and the topological spin quadratic form is valued in~$p$-th roots of unity.
The $SU(3)_1$ theory, for example,
has fusion rule~$\ZZ/3$ and topological spins~$\ZZ/3 \ni a \mapsto e^{2\pi \ii a^2 / 3}$, 
which gives $c_- = 2 \bmod 8$ according to~\eqref{eq:cminustheta}.
The procedure to gap out the boundary is parallel to that for the three-fermion theory:
there exists a local operator algebra~\cite{clifqca1,Haah2023invertible}
consisting of hopping operators of some target abelian anyon theory,
and one can write down a commuting projector Hamiltonian in the bulk
that realizes the anyon theory.
Under a local operator algebra with a spatial boundary,
the commutant of the bulk terms modulo bulk terms themselves
turns out to be generated by Pauli-like operators.
Appealing to~\cite[Theorem~IV.11]{nta3},
we find boundary interaction terms such that 
the strong topological order condition~\eqref{eq:tqo} is met.
We do not know the exact scope of this phenomenon; 
for example, the semion theory~\cite{Shirley2022} is not covered,
and one must work out boundary terms for it.

One may wonder if the gapped boundary can be obtained
just by modifying the local operator algebra at the boundary.
This would bring another problem.
Consider a horizontally extended strip
where the upper boundary is gapped and the lower boundary is gapless.
Since the width of the strip is finite,
the argument of~\cite{Kapustin_2019} gives $c_- = 0$,
whereas~\eqref{eq:cminustheta} predicts~$c_- = 4 \bmod 8$
for the three-fermion theory.
Note that some anyon theories with no Lagrangian subgroup
({\it e.g.}, $\ZZ/5$ fusion rule with topological spins~$e^{2\pi \ii a^2/5}$),
which admit gapped boundaries by our procedure,
give~$1$ for the left-hand side of~\eqref{eq:cminustheta}.

\section{Role of tensor product algebra}

Ref.~\cite{Levin2013} gives a detailed lattice-level argument
as to why any anyon not absorbed at the gapped boundary
must have nontrivial mutual statistics
with some anyon that is absorbed at the boundary.
This conclusion does not hold in the three-fermion example above.
We reformulate a step in~\cite[Appendix~C]{Levin2013} to examine where the argument fails.

Consider a large rectangle~$R$ divided into three vertical rectangles of comparable sizes.
Call the middle rectangle $B$ and the outer ones $A$ and $C$.
Suppose there is a gapped Hamiltonian over~$R = A B C$
with gapped boundaries on all four sides that absorb the same set of anyons.
Take an anyon~$e$ and its antiparticle~$\bar e$ such that 
neither of them can be absorbed into~$\partial R$,
and place~$e$ in~$A$ and $\bar e$ in~$C$ by some horizontal string operator~$S$.
By assumption, there does not exist any operator supported on~$A C$
that can annihilate either excitation.
Let $\psi^{ABC} = \ket{\psi}\!\bra{\psi}$ be the pure ground state on~$R$
and $\phi^{ABC} = \ket{\phi}\!\bra{\phi}$ be the pure state on~$R$ 
with the anyon-antiparticle inserted in~$A C$.
A claim is that the quantum state fidelity~$F(\psi^B,\phi^B)$ is zero
\emph{\textbf{provided}}
the operator algebra on~$R$ is a tensor product of the algebra on~$B$ and the algebra on~$AC$.
To understand this claim, suppose $F(\psi^B, \phi^B) = f > 0$. 
Uhlmann's theorem implies that there exists a unitary~$U^{AC}$
such that the purifications $U^{AC}\ket\psi$ and $\ket\phi$ have overlap~$f > 0$.
Schmidt-decomposing $U^{AC} = \sum_\ell O^A_\ell O^C_\ell$,%
\footnote{This Schmidt decomposition has little to do with the assumption of a tensor product operator algebra.
Since $A$ and $C$ are far separated, this is more generally possible.}
we must have $\bra{\phi} O^A_\ell O^C_\ell \ket{\psi} \neq 0$ for some~$\ell$. 
This contradicts the assumption that the boundary does not absorb $e$ or $\bar e$,
establishing the claim.
Therefore, $F(\psi^B,\phi^B) = 0$,
and we can perfectly distinguish~$\psi^{ABC}$ from~$\phi^{ABC}$ by some observable~$O^B$ supported on~$B$.
Analyzing~$O^B$,
one finds an anyon that can be absorbed into~$B \cap \partial R$
and braids nontrivially with~$e$.

However, our algebra~$\calA$ that we use to realize the three-fermion theory
is \emph{not} a tensor product of subalgebras over subregions~\cite{paper2}.
Indeed, a red string operator~$S$ along~$\partial R$ from~$A$ to~$C$
commutes with every operator on~$B$.%
\footnote{\label{fn:commutant}%
    The commutant of the operators on~$B$ relative to~$\calA_R$
    is not generated
    by operators on~$AC$ and the center of~$\calA_R$.
    This is what fails in view of a more general formulation of
    Uhlmann's theorem~\cite{van_Luijk_2026}.
}
Hence, for the state~$\ket\phi = S\ket\psi$ with this~$S$,
we have $\psi^B=\phi^B$ and $F(\psi^B,\phi^B)=1$.

Here is a simpler example where the nontensor structure of an operator algebra makes the argument of~\cite{Levin2013} invalid.
Consider $\calD = \langle X_i Z_{i+1} \mid i \in \ZZ \rangle$, a subalgebra of the usual qubit algebra on a line,
and a Hamiltonian $H_\calD = - \sum_j X_{2j} Z_{2j+1}$.
A string operator~$S = X_{-10} Y_{-9} Y_{-8} \cdots Y_8 Y_9 Z_{10} \in \calD$
acting on the ground state~$\ket{\psi}$ of~$H_\calD$ excites two terms at the ends of~$S$.
If we divide the line into three subsystems $A = (-\infty,-5)$, $B = [-5,5]$, and $C = (5,\infty)$,
there is no operator~$U^{AC} \in \calD$ supported on~$AC$
such that $\bra{\psi} U^{AC} S \ket{\psi} \neq 0$.
However, every element of~$\calD_B$ commutes with~$S$, and no observable of~$\calD_B$ can distinguish~$S\ket{\psi}$ from~$\ket{\psi}$.
One can readily check that $\calD$ is not a tensor product of~$\calD_B$ and $\calD_{AC}$.

\section{Concluding remarks}

We have presented an example of a local operator algebra
and a topological order built with it
such that the conventional correspondence between
the topological order and gapped boundaries is broken.
We have pointed out a step in establishing the correspondence~\cite{Levin2013}
where the tensor product structure plays a role,
but this is not to say that tensor structure is necessary
for the argument of~\cite{Levin2013};
presently, the tensor structure is only a sufficient condition.
The situation is more curious
in view of conventional field theoretic
arguments~\cite{KapustinSaulina2011,Levin2013,
FuchsSchweigertValentino2013,FreedTeleman2021,KaidiEtAl2022},
in which it is obscure where the operator algebra enters.

Our local operator algebra~$\calA$ is minimal 
in that it has just enough operators to realize 
all topological interactions of the emergent excitations in the bulk.
The bulk algebra~$\calA$ as a net of algebras~\cite{HaagKastler1964,JonesNaaijkensPenneysWallick2025}
satisfies
disjoint additivity and collared Haag duality~\cite{HarlowShaoSorceSrivastava2025,HolfesterSorce2026}
by~\cite[Lemmas~4.10 \& 4.29]{paper1};
however, this does not necessarily guarantee the same properties near boundaries.

Believing in the formula~\eqref{eq:cminustheta} 
for Hamiltonians over tensor product algebras
(Brauer trivial algebras in the language of~\cite{Haah2023invertible,paper1}),
we expect a gapless boundary
for any gapped Hamiltonian over~$\calA$ that does not
admit any nontrivial superselection sectors. 
This is because $\calA$ is its own Brauer inverse~\cite{clifqca1},
so if we stack such a gapped Hamiltonian for a trivial phase
with our~$H_\text{w/bd}$,
we are in a conventional situation with a tensor product algebra
and a gapped Hamiltonian realizing the three-fermion theory.
The trivial phase Hamiltonian over~$\calA$ is likely noncommuting.

We finally remark that our algebra~$\calA$,
at least in the infinite plane without boundaries,
can be characterized by a $\ZZ/2 \times \ZZ/2$ anomalous 1-form symmetry~\cite{RobertsWilliamson2024}
on a tensor product algebra.
Regard $\rho(h^{X,Z})$ as 1-form symmetry generators
on a usual qubit algebra,
take the symmetric subalgebra, and equate the symmetry generators with~$\one$.
Then, the resulting algebra
is bounded-spread isomorphic to the commutant of~$\rho(\calA)$,
which happens to be bounded-spread isomorphic to~$\calA$~\cite{Haah2023invertible}.
All other examples (including the $SU(3)_1$ example) mentioned in passing above
have a similar anomalous 1-form symmetry interpretation~\cite{HsinLamSeiberg2019};
see also~\cite{SunEtAl2026}.
But this interpretation can subtly break down
if we compactify the plane or introduce boundaries.

\section*{Acknowledgments}

The author thanks
Lukasz Fidkowski,
Corey Jones,
Matthew B. Hastings,
David M. Long,
David Penneys,
Nathan Seiberg,
and
Sahand Seifnashri
for valuable discussions.

\section*{AI disclosure}

The author had the idea
of combining the commuting Hamiltonians of~\cite{Haah2023invertible}
with the gapping-out theorem in~\cite{nta3},
came up with the qubit-Majorana algebra~$\calA$,
its isomorphism~$\rho$
to the invertible subalgebra of~\cite{paper2}
using the accompanying Wolfram Mathematica script,
and the boundary Hamiltonian construction,
and found the step in~\cite{Levin2013} that fails over~$\calA$.
Claude Opus 5.6 was used for literature search, proofreading,
and critical feedback on the arguments,
including the suggestion of the commutant formulation in footnote~\ref{fn:commutant}.
ChatGPT 6.3 Astra was also used for literature search and proofreading.

\nocite{apsrev42Control} 
\bibliographystyle{apsrev4-2}
\bibliography{refs}
\end{document}